%% file: 0_main_MSR.tex
\documentclass[conference]{IEEEtran}
\IEEEoverridecommandlockouts

\input{setting_packages}

\input{setting_variable}

\input{setting_fixed}

\def\BibTeX{{\rm B\kern-.05em{\sc i\kern-.025em b}\kern-.08em
    T\kern-.1667em\lower.7ex\hbox{E}\kern-.125emX}}

\begin{document}

\title{``\textit{Fix This, Please}'': The Price of Delegating Tasks to the GitHub Copilot Cloud Agent}

\author{
\IEEEauthorblockN{Yagut Shakizada\IEEEauthorrefmark{1},
Jonan Richards\IEEEauthorrefmark{2},
Gianmario Voria\IEEEauthorrefmark{3},
Hao Li\IEEEauthorrefmark{4},\\
Youmei Fan\IEEEauthorrefmark{1},
Mohammed Sayagh\IEEEauthorrefmark{5},
Mairieli Wessel\IEEEauthorrefmark{2},
Yutaro Kashiwa\IEEEauthorrefmark{1}}
\IEEEauthorblockA{\IEEEauthorrefmark{1}Nara Institute of Science and Technology, Japan \quad
\IEEEauthorrefmark{2}Radboud University, The Netherlands \quad
\IEEEauthorrefmark{3}University of Salerno, Italy\\
\IEEEauthorrefmark{4}Queen's University, Canada \quad
\IEEEauthorrefmark{5}\'Ecole de Technologie Sup\'erieure, Canada\\
shakizada.yagut.ta2@naist.ac.jp,\ \{fan.youmei.fs2, yutaro.kashiwa\}@is.naist.jp,\
\{jonan.richards, mairieli.wessel\}@ru.nl,\\
gvoria@unisa.it,\ hao.li@queensu.ca,\ mohammed.sayagh@etsmtl.ca}
}

\maketitle

\begin{abstract}
Developers on GitHub can now assign an issue to the Copilot cloud agent and receive a pull request, stating the task once rather than over many chat turns. When it misses the intent, the developer’s comment becomes the next prompt, and each run costs credits and review time. Prior work has characterized chat-assistant requests and agent pull-request merge rates, but not the request, its cost, and the follow-up outcome for the same task. Using \dataset, which links prompts, execution traces, token usage, and pull requests for \ntasks agent tasks from \nrepos public repositories, we classify the requests and follow-up prompts of all tasks with an IDE-chat-derived intent taxonomy, using an LLM classifier validated on \nsample manually labeled prompts, and relate request type to cost and outcome. Developers delegate concrete code work: code authoring (\rqCodeAuthPct\%) and failure reporting (\rqFailRepPct\%) initiate roughly seven in ten tasks, whereas question-oriented intents are rare (Inquiry \rqInquiryPct\%). Code-authoring and delegation requests merge most often (\rqMergeCA\% and \rqMergeDE\%), Inquiry requests least (\rqMergeIN\%); the overall \rqMergeAll\% merge rate means that about one resolved pull request in four is rejected, against 46\% of agent fixes on AIDev. Cost, measured in the output tokens the agent generates, is highest for code authoring (\rqOutCA) and lowest for review (\rqOutVA). Follow-up rounds generate \rqThreeTokShare\% of a steered task’s output tokens, mostly iterative modification (\rqThreeIterModRound\%); about half (\rqThreeRepTotal\%) trigger another corrective round, yet most tasks converge and only \rqThreeTakeover\% end in developer takeover. These findings put a price on delegation, showing which tasks merit a one-line request, which asks lead to a merged change, where the cost accumulates, and where collaboration still breaks.
\end{abstract}

\begin{IEEEkeywords}
Coding agents, tokens, pull requests
\end{IEEEkeywords}

\input{1_Introduction}
\input{2_Background}
\input{3_Dataset}

\input{4_ResearchQuestions}
\input{5_Results}
\input{6_Implication}

\input{7_Threats}
\input{8_Conclusion}

\balance
\bibliographystyle{IEEEtran}
\bibliography{references.bib}

\end{document}

%% file: setting_packages.tex
\usepackage{fancyvrb}
\usepackage{xurl}
\usepackage{booktabs}
\usepackage{url}
\usepackage{amsmath,amsfonts}
\usepackage{algorithmic}
\usepackage{graphicx}
\usepackage{textcomp}
\usepackage{xspace}
\usepackage{subcaption}
\usepackage{tabularx}
\usepackage{amsmath}
\usepackage{balance}
\usepackage[table,xcdraw]{xcolor}
\usepackage{framed}
\usepackage{chngpage}
\usepackage[many]{tcolorbox}

\usepackage{hyperref}
\usepackage{makecell}
\usepackage{graphicx}
\usepackage{subcaption}

\usepackage{tikz}
\usetikzlibrary{arrows.meta, positioning, shapes.geometric, fit}
\usepackage{multirow}

%% file: setting_variable.tex
\newcommand{\dataset}{AgentLogs\xspace}
\newcommand{\agent}{GitHub Copilot cloud agent\xspace}

\newcommand{\rqa}{$RQ_1$}
\newcommand{\rqb}{$RQ_2$}
\newcommand{\rqc}{$RQ_3$}

\newcommand{\rqaa}{What do developers ask the agent to do?}
\newcommand{\rqbb}{What does each type of request cost, and what comes back?}
\newcommand{\rqcc}{What do developers ask for in the rounds that follow, and do the rounds converge?}

\newcommand{\rqA}{\rqa: \rqaa}
\newcommand{\rqB}{\rqb: \rqbb}
\newcommand{\rqC}{\rqc: \rqcc}

\newcommand{\ntasks}{363,624\xspace}
\newcommand{\nsessions}{635,886\xspace}
\newcommand{\nrepos}{40,565\xspace}

\newcommand{\nsample}{384\xspace}
\newcommand{\npilot}{30\xspace}

\newcommand{\nafterone}{353{,}432\xspace}

\newcommand{\npopulation}{324{,}695\xspace}

\newcommand{\rqCodeAuthPct}{49.4}
\newcommand{\rqFailRepPct}{21.1}
\newcommand{\rqInquiryPct}{4.6}
\newcommand{\rqValidPct}{13.3}
\newcommand{\rqDelegPct}{10.5}
\newcommand{\rqOthersPct}{1.1}
\newcommand{\rqNewImplPct}{18.2}
\newcommand{\rqIterModPct}{30.6}
\newcommand{\rqCodeRevPct}{13.2}
\newcommand{\rqGenKnowPct}{0.3}
\newcommand{\rqValidSampPct}{5.7}
\newcommand{\rqMultiPct}{35.1}
\newcommand{\rqComboChgSym}{24.8}
\newcommand{\rqComboChgTool}{15.8}
\newcommand{\rqComboChgLog}{6.2}
\newcommand{\rqComboNewTool}{5.5}

\newcommand{\rqArtifactPct}{78.8}
\newcommand{\rqAnchorPct}{64.1}
\newcommand{\rqLexicalPct}{24.5}
\newcommand{\rqTypedPct}{45.0}
\newcommand{\rqPromptMedWords}{21\xspace}
\newcommand{\rqPromptIQRlo}{9}
\newcommand{\rqPromptIQRhi}{55}

\newcommand{\rqArtifactFR}{87.3}
\newcommand{\rqArtifactIN}{47.4}
\newcommand{\rqArtifactVA}{91.5}

\newcommand{\rqMedWordsCA}{35\xspace}

\newcommand{\rqMedWordsDE}{10\xspace}

\newcommand{\rqMergeCA}{78}

\newcommand{\rqChangeCA}{137}

\newcommand{\rqMergeFR}{74}
\newcommand{\rqChangeFR}{46}

\newcommand{\rqMergeIN}{57}
\newcommand{\rqChangeIN}{162}

\newcommand{\rqMergeVA}{83}
\newcommand{\rqChangeVA}{139}

\newcommand{\rqMergeDE}{79}
\newcommand{\rqChangeDE}{115}

\newcommand{\rqMergeAll}{77}

\newcommand{\rqThreeTasksWith}{95{,}224}
\newcommand{\rqThreePctWith}{29.3}
\newcommand{\rqThreeMedRounds}{2}
\newcommand{\rqThreeNRounds}{247{,}838}

\newcommand{\rqOutCA}{17.4k\xspace}
\newcommand{\rqOutFR}{15.9k\xspace}
\newcommand{\rqOutIN}{14.0k\xspace}
\newcommand{\rqOutVA}{3.5k\xspace}

\newcommand{\rqOutAll}{12.7k\xspace}
\newcommand{\rqInMedAll}{1.9M\xspace}
\newcommand{\rqPctRoundIN}{41}
\newcommand{\rqPctRoundVA}{17}
\newcommand{\rqTokCoverage}{71.6}
\newcommand{\rqTokKW}{43{,}511}
\newcommand{\rqThreeTokShare}{57}
\newcommand{\rqThreeMedTokShare}{44}
\newcommand{\rqThreeRhoTokRounds}{0.54}
\newcommand{\rqThreeRhoTokChange}{0.49}
\newcommand{\rqThreeRhoTokFirstChange}{0.44}
\newcommand{\rqThreeRepTotal}{48}

\newcommand{\rqThreeRepFR}{60}

\newcommand{\rqThreeRepVA}{22}

\newcommand{\rqThreeIterModRound}{41.4}
\newcommand{\rqThreeNewImplRound}{7.2}
\newcommand{\rqThreeToolRound}{9.6}

\newcommand{\rqThreeTakeover}{7}

\newcommand{\rqThreeMergeRoundTasks}{73}
\newcommand{\rqThreeMergeOneShot}{68}

\usepackage[]{mdframed}
\definecolor{purple}{HTML}{3a0480}

\mdfdefinestyle{stebox4}{%
linecolor=steBoxLine,linewidth=1pt,%
leftmargin=0cm,rightmargin=0cm,%
roundcorner=5pt,
topline=false,bottomline=true,rightline=false,leftline=false,%
backgroundcolor=gray!15,
frametitlebackgroundcolor=steBoxLine
}

\mdfdefinestyle{steboxSummaryWhite}{%
linecolor=black,linewidth=1pt,%
leftmargin=0cm,rightmargin=0cm,%
roundcorner=5pt,
topline=true,bottomline=true,rightline=false,leftline=false,%
backgroundcolor=gray!15,
frametitlebackgroundcolor=black,
frametitlerule=true,
frametitlerulewidth=1pt
}

\mdfdefinestyle{stebox5}{%
linecolor=black,
linewidth=2pt,%
leftmargin=0cm,rightmargin=0cm,%
roundcorner=5pt,
topline=false,bottomline=false,rightline=false,leftline=true,%
backgroundcolor=gray!15
}

\newcommand{\steResearchQuestionBox}[1]
{   
    \begin{mdframed}[style=stebox5]
    {#1}
    \end{mdframed}
}

%% file: setting_fixed.tex
\definecolor{darkgreen}{rgb}{0, 0.5, 0} %
\definecolor{whitesmoke}{rgb}{0.99, 0.99, 0.99} %

\def\fig#1{Figure~\ref{#1}}
\def\tab#1{Table~\ref{#1}}

\def\sec#1{Section~\ref{#1}}
\def\Underline{\setbox0\hbox\bgroup\let\\\endUnderline}
\def\endUnderline{\vphantom{y}\egroup\smash{\underline{\box0}}\\}
\def\|{\verb|}

\newcounter{findings_no}

\def\thesubsubsectiondis{\unskip\arabic{subsubsection})}

\usepackage{listings}
\definecolor{backcolour}{rgb}{0.95,0.95,0.92}
\lstdefinelanguage{diff}{
  morecomment=**[f][\color{red}]{-},         %
  morecomment=**[f][\color{darkgreen}]{+},       %
  moredelim=**[is][\bfseries]{@@}{@@},
}
\definecolor{backcolour}{rgb}{0.95,0.95,0.92}
\lstdefinelanguage{commit}{ %
  breakindent = 0pt,
  numbers=none,
  backgroundcolor=\color{white},
  frame=single,
  xleftmargin=3.5em,
  numbersep=0em,
  xrightmargin=1.5em,
}

\usepackage[many]{tcolorbox}  
\tcbuselibrary{listings,breakable}
\definecolor{main}{HTML}{D0D3D4}    %
\definecolor{sub}{HTML}{D0D3D4}     %
\newtcolorbox{dbox}{
    left=2pt,right=2pt,top=2pt,bottom=2pt,
    enhanced, %
    boxrule = 0pt,%
    enlarge top by=5pt,%
    enlarge bottom by=3pt,%
  }
\tcbset{
    sharp corners,
    before skip = 0.1cm,    %
    after skip = 0.01cm      %
}

\def\summarybox#1#2{
\begin{tcolorbox}[
  enhanced,
  title=#1,
  colframe=darkgray,
  boxsep=1mm,
  left=2mm, right=2mm,
  top=1mm, bottom=1mm,
  before skip=6pt, after skip=6pt,
]
    #2
\end{tcolorbox}
}

%% file: 1_Introduction.tex
\section{Introduction}
\label{sec:intro}

``\emph{Fix this, please.}'' A developer writes it on an issue, assigns the issue to the \agent, and the agent takes it from there. The agent reads the bug report, locates the code, writes a fix, runs the tests, and opens a pull request~\cite{agentlogs}. On GitHub this is now a built-in feature. Assigning an issue, or mentioning \texttt{@copilot} in a pull request comment, hands over the whole task~\cite{github-copilot-agents, github-cloud-agent}. As Figure~\ref{fig:screenshot_fixbug} shows, a one-line request can come back as a pull request that gets merged. 

What seems to have disappeared here is the conversation between developer and AI. With a chat assistant, a developer does not write the specification in one go. The work takes shape over a series of turns: the developer looks at a suggestion, says what is missing, looks again, and corrects again~\cite{tang2026programming}. 

The agent has no such turns. The developer speaks once, leaves, and the answer comes back as a pull request. But the conversation has not actually gone away. If the pull request misses the intent, the developer writes a comment; the comment becomes the next prompt, the agent runs again, and the pull request is updated. This continues until the pull request is merged or the developer gives up and finishes the work by hand. Delegation did not end the conversation. It moved the conversation from the editor into the pull request and put a price on every turn: each run consumes paid credits, and each round consumes review time.

Yet every delegation rests on decisions that have no evidence behind them. A developer decides which tasks to hand over, how much to write in the first prompt, and whether to keep steering or finish the work by hand; a platform decides what a run costs and how the agent behaves by default. These decisions turn on three things we do not know: which requests come back merged, where the cost of a task accumulates, and whether the rounds converge or are abandoned. Only the exit is visible: close to half of the fixes that agents propose are not merged~\cite{abujadallah2026rejection}, and we cannot tell whether the first prompt said too little, the run went wrong, or the rounds failed to repair it. Without evidence, developers delegate by intuition, platforms set prices and defaults by assumption, and researchers assume that what was learned from chat conversations~\cite{hao2024shared, tang2026programming} carries over to delegation.

Answering these questions requires observing the same task from the first prompt to the merge. Prior studies have seen one end or the other. Studies of chat conversations~\cite{xiao2024devgpt, tang2026programming} observe what developers ask, but not what the request produces; studies of agent pull requests~\cite{li2026aidev, abujadallah2026rejection} observe what is merged, but not what was asked, how many rounds it took, or what it cost. The recently released \dataset dataset~\cite{agentlogs} joins the two ends: for \ntasks tasks and \nsessions sessions from \nrepos public repositories, it links the prompt of every session, its execution trace and token usage, and the pull request it produced.

In this paper, we use \dataset to follow delegated tasks from the first prompt to the merge, observing what developers say at each stage of the relocated conversation, what each stage costs, and what it produces. \textit{Our aim is to provide the evidence these decisions currently lack: which tasks are worth handing to the agent, and what it takes to bring them to a merge.}

To this end, we organize the study around the three stages of the conversation. \rqa{} (\emph{Ask Types}) classifies what developers ask the agent to do in the first prompt, using an intent taxonomy derived from IDE chat~\cite{tang2026programming} so that delegation and conversation are measured on the same scale. \rqb{} (\emph{Cost and Outcome}) links each type of ask to what it costs and what comes back, namely the rounds it draws, the tokens it consumes, the size of the change, and whether the pull request is merged. \rqc{} (\emph{Follow-up Rounds}) opens the rounds themselves, measuring the share of the cost they carry, what developers ask for in them, and whether they converge to a merge or end with the developer taking over.

Developers delegate concrete code work. Code authoring (\rqCodeAuthPct\%) and failure reporting (\rqFailRepPct\%) open seven in ten tasks, while questions are rare (\rqInquiryPct\%). Most tasks are one-shot, and \rqMergeAll\% of the resolved pull requests are merged, but outcomes diverge by type of ask: Code Authoring and Delegation asks merge most often (\rqMergeCA\% and \rqMergeDE\%), whereas Inquiry asks merge least (\rqMergeIN\%). The cost of delegation accumulates in the rounds. The \rqThreePctWith\% of tasks that draw at least one round generate \rqThreeTokShare\% of their output tokens after the first session, and \rqThreeRepTotal\% of these rounds are followed by a further correction. Yet the rounds mostly converge, and only \rqThreeTakeover\% of steered tasks end with the developer finishing the work by hand.

\input{100_Fig/Sec2_Screenshot_FixBug}

Our study makes the following contributions:

\begin{itemize}
    \item A manually labeled sample and coding guide that apply one taxonomy to both initiating and follow-up prompts, which shows on the same scale how delegated prompts differ from chat and how corrections move from the first prompt into the rounds.
    \item The first quantitative comparison that links request type to token cost, rounds, merge outcome, and change size for the same task.
    \item An analysis of the rounds that connects their share of the cost, their content, and whether they converge.
    \item A replication package~\cite{replication} with the sample, labels, coding guides, and analysis scripts.
\end{itemize}

%% file: 100_Fig/Sec2_Screenshot_FixBug.tex
\begin{figure}[t]
\centering
\includegraphics[width=\columnwidth]{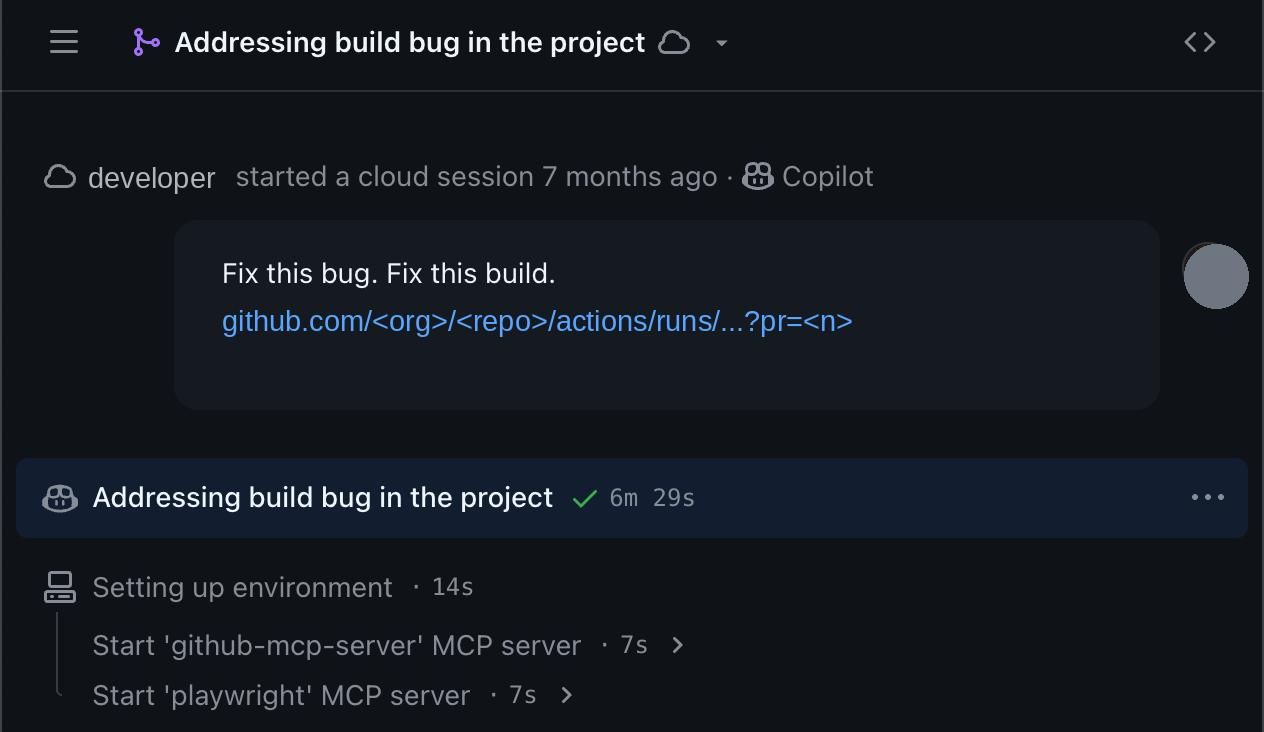}
\caption{A terse, under-specified ask (``Fix this bug. Fix this build.'') delegated to the coding agent. 
}
\label{fig:screenshot_fixbug}
\end{figure}

%% file: 2_Background.tex
\section{Background and Related Work}
\label{sec:background}

\subsection{The GitHub Copilot Cloud Agent and Terminology}
\label{sec:background-agent}

GitHub Copilot began as an inline code completion tool, later added a chat interface, and now includes a cloud agent to which developers delegate whole tasks~\cite{github-copilot-agents}. \fig{fig:workflow} shows the delegation workflow.
\input{100_Fig/Sec2_Workflow}
Throughout the paper, we describe this workflow with the vocabulary below. \emph{Task}, \emph{session}, and \emph{session log} follow the data model of \dataset~\cite{agentlogs}, so that our measures map directly onto its records; \emph{entry point}, \emph{ask}, and \emph{round} are terms we introduce on top of it.

\smallskip
\noindent \textbf{Task.} A unit of work delegated to the agent, consisting of a natural-language request and the repository context in which it is issued. A task groups the sessions that work on it and links to the pull request they produce.

\noindent \textbf{Entry point.} The channel through which a task is created: an issue assigned to Copilot, an \texttt{@copilot} mention in a pull request comment, the agent page on GitHub.com, or a connected tool such as Jira or Slack~\cite{github-cloud-agent, github-integrations}.

\noindent \textbf{Session.} One run of the agent on a task, in a sandboxed clone of the repository where it explores the code, edits files, runs builds and tests, and commits. The first session typically opens a draft pull request for the developer to review~\cite{github-cloud-agent}.

\noindent \textbf{Ask.} The prompt of a task's first session, that is, the request with which the developer delegates the task.

\noindent \textbf{Round.} Every later session of a task that a developer starts, typically through a review comment to the agent, in which the agent revises the change on the same branch. The developer's request is recorded as the round's prompt, in the same form as the ask. Automatic re-runs without a developer prompt, e.g., after a CI failure, are not rounds. We call a task with at least one round \emph{steered}, and a task without rounds \emph{one-shot}.

\noindent \textbf{Session log.} The record of a session: its prompt, the model's intermediate output, every tool call, the token usage per model turn, and the model identifier~\cite{agentlogs}.

\noindent \textbf{Credits.} The premium requests a session consumes from the developer's Copilot plan~\cite{github-cloud-agent}. Because credits and tokens are recorded per session, the cost of the ask and the cost of each round can be separated.
\smallskip

\subsection{Related Work}
\label{sec:related}

\textbf{Agentic coding.} Research on LLMs for software engineering first concentrated on assistance, through code completion and conversational help~\cite{xiao2024devgpt, richards2026notwo, tang2026programming}. Agentic coding instead gives the AI autonomy over a whole task, including tool use, execution, and submission of the result. Benchmarks such as SWE-bench evaluate this capability on curated issue-fixing tasks~\cite{jimenez2024swebench}, and commercial agents such as OpenAI Codex, Devin, Cursor, Claude Code, and the \agent now perform such tasks in production repositories~\cite{li2026aidev}. Benchmarks, however, say little about which tasks developers delegate, how they phrase them, and how they handle the results, which only field data can reveal.

\textbf{Studies based on DevGPT.} DevGPT~\cite{xiao2024devgpt} collects 29,778 prompts and responses from developer-ChatGPT conversations shared on GitHub and Hacker News, and served as the MSR 2024 mining challenge dataset. Hao et al.~\cite{hao2024shared} identified 16 types of software engineering inquiries in conversations shared in pull requests and issues, Siddiq et al.~\cite{siddiq2024quality} assessed the quality of the generated code, and AlOmar et al.~\cite{msr2024refactoring} studied refactoring conversations. These studies describe requests to an assistant that has no access to the repository, returns only text, and is observed through conversations that developers chose to share. Asks directed at the cloud agent differ on all three points, so findings about conversational requests do not automatically transfer to delegation.

\textbf{Studies based on AIDev.} AIDev~\cite{li2026aidev} aggregates 932,791 agent-authored pull requests from five coding agents across 116,211 repositories. Abujadallah et al.~\cite{abujadallah2026rejection} found that 46.41\% of agent-proposed fixes are rejected and derived 14 rejection reasons from 306 non-merged pull requests, and Ehsani et al.~\cite{ehsani2026fail} derived a taxonomy of why agent pull requests are not merged from 600 of them. Other work examined the security of agentic pull requests~\cite{security-agentic-prs, security-insights-prs}, adoption in mobile ecosystems~\cite{mobile-adoption}, how agents describe their pull requests and how reviewers respond~\cite{watanabe2026communicate}, how vulnerability identifiers are referenced~\cite{rooijendijk2026cve}, and who fixes merged agent pull requests afterwards~\cite{takerngsaksiri2026finishes}. All these studies start where the pull request starts, so the original ask, the sessions behind the pull request, their cost, and the asks that never produced a pull request remain out of view.

\textbf{Pull requests and bots in open source.} Agent contributions arrive as pull requests, the unit of the pull-based development model, in which social and technical signals have long been shown to shape whether a contribution is merged~\cite{DBLP:conf/icse/GousiosPD14, DBLP:conf/icse/TsayDH14}. They also join a population of non-human actors, as bots are by now established participants on issues and pull requests~\cite{DBLP:journals/pacmhci/WesselSSWPCG18}; separating bot activity from developers' is a recognized problem that we confront when isolating developer rounds and reactions~\cite{DBLP:journals/jss/GolzadehDLM21}.

\textbf{Taxonomies of developer prompts.} To classify what developers ask, we need a coding scheme. Several taxonomies describe conversational requests. Hao et al.~\cite{hao2024shared} derived 16 inquiry types from shared ChatGPT conversations, and Richards et al.~\cite{richards2026notwo} conducted a think-aloud study with 27 developers interacting with GitHub Copilot chat and identified five interaction modes (Navigator, Autopilot, Deputy, Technician, and Scholar) grounded in distinctive prompt types. Both describe assistants without repository access. Closer to our setting, Tang et al.~\cite{tang2026programming} analyzed 74,998 developer messages from 11,579 chat sessions with the IDE-integrated assistants Cursor and GitHub Copilot, committed to 1,300 public repositories by 899 developers, and built a behavioral intent taxonomy through iterative abductive coding. The taxonomy classifies a message by the act it performs rather than by its topic, is multi-label, and comprises 7 main categories and 20 subcategories, namely \emph{Code Authoring}, \emph{Failure Reporting}, \emph{Inquiry}, \emph{Context Specification}, \emph{Validation}, \emph{Delegation}, and \emph{Workflow Control}, each split into subcategories such as New Implementation, Symptom Description, Information Injection, or Toolchain Operation \cite{tang2026programming}. Three properties make it the natural lens for delegated prompts. First, it was derived from assistants that, like the cloud agent, work inside the repository with file access and tool execution, so its categories already reflect requests phrased around a codebase rather than around pasted snippets. Second, it covers not only requests for code but also failure reports, context provision, constraints on assistant behavior, and delegation of documentation and toolchain work, all of which are plausible contents of a delegated task. Third, its authors report the intent distribution of IDE chat both for session-opening messages and for all messages, which gives our asks and our follow-up prompts a direct point of comparison. We adopt this taxonomy as the coding scheme for both \rqa and \rqc, keeping its multi-label design.

\smallskip
\textbf{Novelty of This Study.} 
To the best of our knowledge, this is the first study to follow delegated tasks in the field from the ask to the merge. With respect to DevGPT-based studies, we classify the asks directed at an agent that works inside the repository, and we observe what each ask produced. With respect to AIDev-based studies, we start from the ask rather than from the pull request, and we observe the sessions behind each pull request, their cost, and the rounds that developers and agent exchange, including the prompts that start them. With respect to the IDE-chat taxonomy of Tang et al.~\cite{tang2026programming}, we apply the same scheme to both asks and rounds, so that delegation and conversation are measured on the same scale.

%% file: 100_Fig/Sec2_Workflow.tex
\begin{figure*}[t]
\centering
\begin{tikzpicture}[
    font=\footnotesize,
    entry/.style={rectangle, rounded corners=2pt, draw=black!60, fill=blue!8, minimum width=3.15cm, minimum height=0.95cm, align=center, inner sep=2pt},
    stage/.style={rectangle, rounded corners=2pt, draw=black!70, fill=orange!12, minimum height=2.05cm, align=center, inner sep=3pt},
    artifact/.style={rectangle, rounded corners=2pt, draw=black!70, fill=green!10, minimum width=2.4cm, minimum height=0.85cm, align=center, inner sep=2pt},
    lbl/.style={font=\scriptsize\itshape, text=black!60},
    arr/.style={-{Stealth[length=2mm]}, thick}
]
\node[entry] (issue) {Issue assignment\\ \scriptsize e.g., assign issue\\[-1pt] \scriptsize to Copilot};
\node[entry, right=0.12cm of issue] (prcomment) {Pull request comment\\ \scriptsize e.g., @copilot fix this};
\node[entry, below=0.12cm of issue] (webui) {GitHub web interface\\ \scriptsize agent page, prompt box};
\node[entry, below=0.12cm of prcomment] (external) {Connected tools\\ \scriptsize Jira, Linear, Slack,\\[-1pt] \scriptsize automations};
\node[draw=black!30, dashed, rounded corners=3pt, inner sep=2pt, fit=(issue)(external)] (entries) {};
\node[lbl, anchor=south] at (entries.north) {Entry points};
\node[stage, right=0.5cm of entries, minimum width=1.9cm] (task) {\textbf{Agent task}\\ \scriptsize the ask +\\ \scriptsize repository context};
\node[stage, right=0.5cm of task, minimum width=3.3cm] (session) {\textbf{Agent session}\\[1pt] \scriptsize temporary environment:\\ \scriptsize explore \(\rightarrow\) plan \(\rightarrow\) edit files\\ \scriptsize \(\rightarrow\) run commands \(\rightarrow\) commit};
\node[artifact, anchor=north west] (pr) at ([xshift=0.5cm]session.north east) {Draft pull request\\ \scriptsize + summary};
\node[artifact, anchor=south west] (log) at ([xshift=0.5cm]session.south east) {Session log\\ \scriptsize prompts, reasoning,\\[-1pt] \scriptsize tool calls, token usage};
\node[stage, right=0.5cm of pr, fill=red!8, minimum height=0.85cm, minimum width=2.1cm] (review) {Developer review\\ \scriptsize comments, requests};
\draw[arr] (entries.east) -- (task.west);
\draw[arr] (task.east) -- (session.west);
\draw[arr] (session.east |- pr.west) -- (pr.west);
\draw[arr] (session.east |- log.west) -- (log.west);
\draw[arr] (pr.east) -- (review.west);
\draw[arr] (review.north) -- ++(0,0.3) -| node[lbl, pos=0.25, above] {follow-up round} (session.north);
\end{tikzpicture}
\caption{Delegation workflow of the GitHub Copilot cloud agent~\cite{github-cloud-agent}.}
\label{fig:workflow}
\end{figure*}
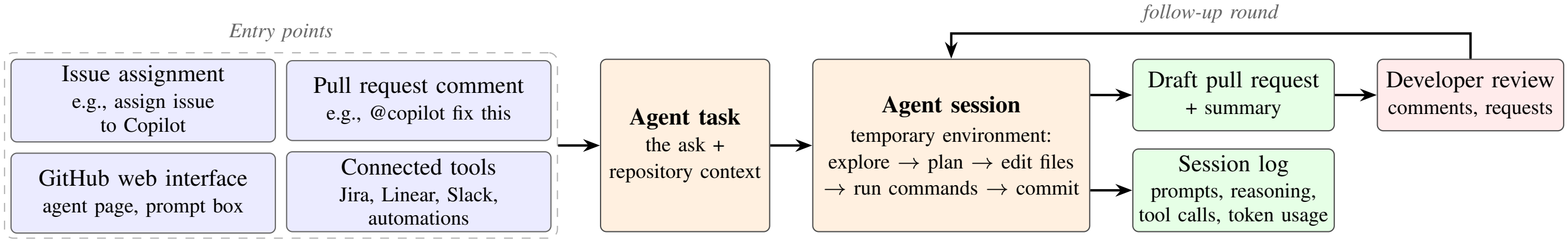

%% file: 3_Dataset.tex
\section{Dataset}
\label{sec:dataset}

\subsection{Dataset Overview}
\label{sec:dataset-overview}

We use \dataset~\cite{agentlogs} (version 1.0-20261008), a dataset of GitHub Copilot cloud agent activity mined from public repositories. The dataset was seeded from public GitHub repositories with more than 10 stars and collected as a snapshot through August 30, 2026 through GitHub and Copilot API endpoints; 2.18\% of the seeded repositories had at least one agent task~\cite{agentlogs}. The snapshot covers 40,565 repositories with at least one agent task, 363,624 agent tasks, 635,886 agent sessions, and 75,631,136 log entries.

Three properties of \dataset are central to our study design. First, \emph{tasks and sessions are linked}: each task groups the sessions that worked on it, and each session records the prompt that initiated it, so we can identify the first, task-defining ask and separate it from feedback-driven follow-ups. Second, \emph{sessions carry usage metadata and model identifiers}, which allows estimating the cost of a task in tokens and premium request credits. Third, \emph{tasks and sessions link to the pull requests they create}, and the dataset records each pull request’s state, additions, deletions, and changed files together with its timeline of comment and review events, which lets us observe change sizes, merge decisions, and the structure of developer feedback directly. In combination, these links connect the three views our research questions need: the ask (\rqa), the outcome (\rqb), and the rounds (\rqc).

\subsection{Filtering}
\label{sec:filtering}

The raw session table (635,886 sessions) is not directly suitable for studying what developers ask, because it mixes task-defining asks with automatic continuations. We apply two filtering steps.

\textbf{F1: Task-initiating sessions only.} We keep only the first session of each task. Later sessions are typically triggered by review comments and thus contain feedback rather than a fresh ask; they are analyzed as human iterations in \rqb\ and as reactions in \rqc, not as ask types in \rqa. This step retains \nafterone{} sessions.

\textbf{F2: Developer-formulated asks only.} We exclude first sessions whose prompt, once platform-generated wrapper text is stripped, carries no developer-written content; the classifier of \sec{sec:rq1} marks these as \emph{missing}. These are automatic task creations rather than human asks. Review-request sessions are the one exception: they carry no developer-written prompt, but the request itself is the developer’s act (Code Review), so we label them by rule rather than by the classifier. This leaves \npopulation{} developer-formulated asks, the population for subsequent analysis.

%% file: 4_ResearchQuestions.tex
\section{Empirical Study}
\label{sec:rqs}

The \emph{goal} of the study is to characterize the conversation that delegation moves into the pull request, from the ask that opens a task, through the rounds that follow it, to the merge or the abandonment that closes it, with the \emph{purpose} of putting a price on each stage of this conversation. The \emph{perspective} is of both researchers, who study how developers interact with autonomous coding agents, and practitioners, namely developers who decide which tasks to delegate and platform designers who set the defaults and prices of delegation.

\subsection{Research Questions}
\label{sec:rq-definition}

What developers request from conversational assistants is well studied. Hao et al.~\cite{hao2024shared} identified 16 inquiry types in shared ChatGPT conversations, Richards et al.~\cite{richards2026notwo} identified the prompt types behind five interaction modes in Copilot chat, DevGPT-based studies characterized conversational topics~\cite{msr2024refactoring}, and Tang et al.~\cite{tang2026programming} found in 74,998 IDE-chat messages that developers specify progressively, through iterative modification and failure reports, with new implementation requests under 6\% of messages. An ask to an autonomous agent works under different affordances: the agent sees the repository, executes code, and returns a pull request; the developer pays per run, and no turn-by-turn loop exists until the pull request comes back. We therefore expect the intent distribution to shift. Because the ask must carry the whole specification, implementation requests and upfront symptom descriptions may grow, while corrections and continuations move to the rounds studied in \rqc. Questions may lose their purpose when the answer is a pull request, and context may migrate into repository instruction files~\cite{github-custom-agents}. AIDev-based studies label agent pull requests with coarse categories such as fix or feature~\cite{mobile-adoption, abujadallah2026rejection}, but such labels describe the produced change rather than the ask, and miss asks that never reached a pull request. Our first research question classifies the asks themselves, reusing a taxonomy derived from IDE chat as the starting point for the coding scheme.

\steResearchQuestionBox{\textbf{RQ\textsubscript{1} (Ask Types)}. \emph{\rqaa}}

A delegated task is paid for in the computation every session performs, billed in credits, and the developer time spent on review rounds, and what comes back is a pull request, merged or not. Studies on AIDev show that nearly half of agent-proposed fixes are rejected~\cite{abujadallah2026rejection} and that acceptance varies across task categories and ecosystems~\cite{mobile-adoption}. Because they inspect the pull request, however, they cannot relate outcomes to the ask, nor observe the rounds and computation behind it. This matters for practice: if, for example, New Implementation asks needed several rounds and merged rarely while Documentation asks merged in one session, platform defaults, delegation guidelines, and budgets should treat them differently. Our second research question makes this comparison by joining, for each task in the filtered population, the ask type from the \rqa\ classifier with the sessions, their usage, and the pull request recorded in \dataset.

\steResearchQuestionBox{\textbf{RQ\textsubscript{2} (Cost and Outcome)}. \emph{\rqbb}}

\rqb\ counts the rounds, while our third research question opens them to answer three open questions, each bearing on the price of delegation. First, how much of a task's cost the rounds carry, which tells whether an expensive task is expensive because the change is large or because it had to be corrected, and thus whether a fuller ask could have saved the cost. Second, what developers ask for in the rounds, where the corrections and error-persistence signals of IDE chat should resurface once they leave the ask (\rqa); coding the rounds with the same taxonomy measures asks and rounds on one scale. Third, whether the rounds converge, settling the concern, drawing another round on it, or ending with the developer closing the pull request or finishing the work by hand. Prior work offers only partial views. Abujadallah et al.~\cite{abujadallah2026rejection} cover only rejected fixes and only the developer's side, without the session a comment triggered, and lab studies such as Richards et al.~\cite{richards2026notwo} observe corrections to a conversational assistant, which differ in medium, granularity, and stakes from asynchronous pull request review. \dataset records every round as a session with its own prompt, usage, and commits, so we can follow each round from the developer's prompt to the agent's response and on to the next prompt.

\steResearchQuestionBox{\textbf{RQ\textsubscript{3} (Follow-up Rounds)}. \emph{\rqcc}}

\subsection{RQ\textsubscript{1} (Ask Types) --- Data Collection and Analysis}
\label{sec:rq1}
We manually code a prompt sample with a taxonomy adapted from IDE chat \cite{tang2026programming}, then validate an LLM classifier on these labels and apply it to all asks.

\textbf{Sampling.} We draw a simple random sample sized for a 95\% confidence level and a $\pm$5\% margin of error; for populations of this size, the required sample is \nsample sessions~\cite{cochran1977sampling}. We sample at the session level, because the session prompt is the unit the classifier labels. We therefore draw from all sessions whose prompt carries developer-written content, whether recorded on the session or parsed from its log, which includes both asks and the prompts of later rounds, rather than from the filtered population of asks of \sec{sec:filtering}. We exclude review-request sessions, the only event type that never carries a developer-written prompt: the codebook always maps them to Code Review, so we label them by rule and keep them out of both the LLM classification and its validation.

\textbf{Coding scheme.} We classify prompts with an adapted subset of the behavioral intent taxonomy of Tang et al.~\cite{tang2026programming}. We use the codebook's definitions, key signals, and boundary notes as the basis of our coding guide, and add decision rules where the delegation setting requires them, for example, that the title and body of an assigned issue count as the ask. The taxonomy is multi-label by design, because one message can combine several acts (e.g., supplying a file reference and requesting an implementation); we keep this property. Because the taxonomy was derived from IDE chat sessions rather than from delegation, we treat it as a tested starting point rather than a closed frame, and refine it over the coding steps described below. The final codebook comprises six main categories and fourteen labels: \emph{Code Authoring} (New Implementation, Iterative Modification, Unspecified Authoring), \emph{Failure Reporting} (Log Paste, Symptom Description, Unspecified Failure), \emph{Inquiry} (Planning \& Consultation, Project Comprehension, General Knowledge Query), \emph{Validation} (Code Review, Runtime Inspection), \emph{Delegation} (Documentation, Toolchain Operation), and \emph{Others}, which collects prompts that fit no label; \tab{tab:rq1} lists them with short definitions. The same labels classify both the asks and the prompts of the follow-up rounds.

\textbf{Procedure.} Coders see the prompt that started the session together with the context the agent receives with it, namely the repository name and description and a natural-language description of how the task was triggered (its entry point), but not the session log, its outcome, or any other task metadata, so outcome knowledge cannot bias the label. Following the multi-label design of the taxonomy, each coder assigns every label that applies to a prompt.
We measure agreement with Cohen's kappa~\cite{cohen1960kappa}, interpreted on the scale of Landis and Koch~\cite{landis1977measurement}, per label on the binary presence of each label and macro-averaged over labels, as Tang et al.~\cite{tang2026programming} do. The coding proceeded in four steps. \emph{(i) Calibration.} Two authors independently coded \npilot sampled sessions and revised the examples and boundary notes of the codebook to resolve their disagreements. \emph{(ii) Double coding.} Five authors coded the remaining 354 sessions with the revised codebook, two coders per session, and the first two coders re-coded the \npilot calibration sessions, reaching an average per-label $\kappa$ of 0.512. Disagreements were resolved by a third author among the five who had not coded the session. The least reliable labels were those that capture the dialogue management of IDE chat, which a delegated prompt folds into the task it requests (\sec{sec:res-rq1}). We therefore removed these labels and merged those whose distinction our analysis does not need, obtaining the codebook above. This process is detailed in our replication package. Mapping the double-coded labels to this codebook, without re-coding, raises the average per-label $\kappa$ to 0.621. \emph{(iii) Second calibration.} All five authors coded the \npilot calibration sessions with the new codebook, refined its examples and boundary notes, and agreed on a final label set for each of them. \emph{(iv) Final coding.} The five authors coded the remaining 354 sessions with the final codebook, one coder per session. These final labels, agreed upon for the calibration sessions and assigned by a single coder for the others, are the ground truth against which we validate the classifier. We report the distribution of labels at both taxonomy levels, the share of multi-label prompts, and the most frequent label combinations. We also record prompt length and whether the ask references repository artifacts, reporting both per category to gauge how fully developers specify a task upfront.

\textbf{Scaling the classification.} The manual labels serve a second purpose. The sample is sized for estimates over all session prompts, but \rqb\ and \rqc\ compare ask types on cost and outcome, and at the subcategory level a sample of \nsample prompts leaves many types with too few tasks to compare. We therefore use the final manual labels to validate an LLM classifier and apply it to the ask of every task in the filtered population (\npopulation tasks) and, in \rqc, to the prompt of every round. The classifier is GPT-6 Luna (API model \texttt{gpt-6-luna}), prompted at the model's default (medium) reasoning effort, as it does not expose a temperature parameter, with the full coding guide: the definitions, key signals, boundary notes, and example phrases of the codebook together with our decision rules. It receives exactly what the human coders see and returns its labels in a fixed JSON format. As in the classification prompt of Tang et al.~\cite{tang2026programming}, the classifier returns every applicable label ordered by dominance, that is, from the act that most characterizes the prompt to the least. We take the first label as the \emph{primary} label of the prompt, which assigns each ask to a single type in \rqb\ and \rqc. Our validation, like theirs, covers which labels are assigned rather than their order. The classifier cannot create new codes; prompts that fit no label go to \emph{Others}. We tuned the prompt of the classifier on a separate random sample of \npilot sessions, disjoint from the \nsample sessions used for validation. We validate the classifier against the final manual labels of all \nsample sessions with the macro-averaged per-label Cohen's kappa, and additionally report precision and recall per main category together with the confusion matrix. We accept the classifier if its per-label agreement with the final labels is at least as high as the agreement between human coders under the final codebook (step (ii)). The classifier, its prompt, and all labels are part of the replication package.
\subsection{RQ\textsubscript{2} (Cost and Outcome) --- Data Collection and Analysis}
\label{sec:rq2}
For each task in the filtered population (\npopulation tasks), identified by its primary label assigned by the classifier of \rqa, we compute the following metrics and compare them across ask types. We repeat every computation on the tasks of the \nsample manually labeled prompts as a check; those results are in the replication package, and we point out any place where they differ from the population.

\textbf{Rounds.} We count the developer-driven sessions in the task beyond the first (\sec{sec:background-agent}); automatic re-runs that carry no developer prompt, such as a re-run after a CI failure, are excluded, as in \rqc. A round can bundle several review comments; we treat the round as the unit here and handle bundled comments in \rqc\ through multi-label coding. Because the median task has no round, we report the share of tasks that draw at least one, per ask type.

\textbf{Tokens.} We measure the cost of a task by the tokens its sessions consume, recorded per session in the logs~\cite{agentlogs}. Because input tokens are dominated by cached repository context that the agent re-reads on every turn, they reflect repository size more than the work done; we therefore use \emph{output} (completion) tokens as the cost metric and report input only for reference. Token usage is recorded for \rqTokCoverage\% of tasks (the sessions whose logs we have); we compute token metrics over those and treat the rest as missing, as we do for change size. The premium-request credits a task is billed are charged per session rather than per token, so they track the number of runs rather than the work done; we report them only as a secondary, billing-side figure.

\textbf{Change size.} For each pull request, \dataset records the number of added and deleted lines; we report their sum as the change size. We report medians because change sizes are heavily skewed.

\textbf{Merge rate.} Each task links to the pull requests it created. We read the pull request's recorded state in \dataset to determine whether the associated pull request was merged, closed without merging, or still open at the dataset's collection time. We compute the merge rate per ask type over tasks with a resolved (merged or closed) pull request.

\textbf{Analysis.} We compare the per-task metrics across ask types with Kruskal-Wallis tests~\cite{kruskal1952ranks}, followed by pairwise Mann-Whitney tests~\cite{mann1947test} with Holm correction~\cite{holm1979simple}, and quantify effect sizes with Cliff's delta~\cite{cliff1993dominance}. Merge rates and the share of tasks with a round are compared with chi-squared tests. We run the comparisons at the level of the six main categories of the taxonomy (\tab{tab:rq2}). Because the population is large, small differences reach statistical significance, so we base the interpretation on effect sizes and use significance only as a filter. We interpret comparisons descriptively, not causally, because ask type is not randomly assigned and may correlate with repository and developer characteristics.

\subsection{RQ\textsubscript{3} (Follow-up Rounds) --- Data Collection and Analysis}
\label{sec:rq3}
\textbf{Data.} For every task in the filtered population, we take all sessions after the first together with the prompt that started each of them. Follow-up prompts may wrap the developer's comment in platform-generated text, and automatic re-runs, for example after a CI failure, may appear as sessions without a developer prompt. As in F2 (\sec{sec:filtering}), we exclude later sessions that carry no developer-written content once platform-generated text is stripped (the classifier marks them \emph{missing}); such sessions are counted as agent re-runs, not as rounds. This leaves \rqThreeNRounds\ rounds across \rqThreeTasksWith\ tasks. For the end state of a task, we use the pull request timeline, and we distinguish human accounts from the agent and other bots by the recorded account type and the \texttt{[bot]} suffix. A few automation accounts carry neither marker; reclassifying every such account changes the takeover rate reported below by less than a tenth of a percentage point, so the end states are robust to their treatment.

\textbf{Cost decomposition.} For each task with at least one round, we split the output tokens computed in \rqb\ into the first session and the sum of the rounds, and report the share generated by the rounds. To tell whether cost follows the size of the change or the number of rounds, we report Spearman correlations of a task's total output tokens with its change size and with its number of rounds, and the correlation of first-session output tokens with change size alone.

\textbf{Coding.} Follow-up prompts are classified with the same validated classifier as the asks (\rqa), applied to every later session. The adapted codebook keeps no separate dialogue-management labels, so a corrective move folds into the task label it carries (\sec{sec:rq1}): a comment that the previous fix did not work is coded Failure Reporting, a comment that redirects the change is coded Iterative Modification, and a comment that approves the change and adds a request takes the requested act. The classifier receives the same input as for asks, but not the end state of the task, and returns its labels ordered by dominance, the first taken as primary. We compare the distribution of primary labels over follow-up prompts with the distribution over asks from \rqa, and cross-tabulate follow-up intents with the ask types of \rqa.

\textbf{Convergence.} We label a round as \emph{repeated} when the task has a later \emph{corrective} round, that is, a subsequent round coded Failure Reporting or Iterative Modification, since either signals that the round did not settle the concern. We label the end state of each task as \emph{merged}, \emph{closed} without merge, or \emph{taken over}, where a takeover means that a human account pushed commits to the agent's branch after the agent's last session, read from the timeline. Takeover is a lower bound, because a developer who abandons the branch and reimplements the change elsewhere leaves no trace on it. We report the repeat rate overall, per ask type, and per follow-up intent (\tab{tab:rq3}), and the end states by number of rounds.

%% file: 5_Results.tex
\section{Results}
\label{sec:results}

\subsection{\rqA}
\label{sec:res-rq1}
Table~\ref{tab:rq1} reports the distribution of labels in the manually coded sample of session prompts and of ask types in the full population. Developers mostly ask the agent to produce or repair code. Code Authoring is the primary intent of \rqCodeAuthPct\% of the \npopulation labelled asks, and Failure Reporting is a further \rqFailRepPct\%, so these two categories cover seven in ten asks. Validation accounts for \rqValidPct\%, Delegation \rqDelegPct\%, Inquiry \rqInquiryPct\%, and Others \rqOthersPct\%.
\input{200_Table/Sec4_RQ1_AskTypes}

Within Code Authoring, Iterative Modification is the largest subcategory at \rqIterModPct\%, ahead of New Implementation at \rqNewImplPct\%, so incremental work on existing code, not new functionality, is the dominant form of code authoring. Even so, nearly a fifth of all asks hand the agent a whole new capability to build.

Question-asking is rare: Inquiry is only \rqInquiryPct\% of asks, and General Knowledge Query \rqGenKnowPct\%. One likely reason is the medium: a delegated ask returns a pull request rather than a reply, so developers state work to be done instead of questions to be answered. Validation asks (\rqValidPct\%, almost all Code Review at \rqCodeRevPct\%) run the other way. GitHub's review-request entry point assigns the agent to review an existing pull request, and the codebook maps those sessions to Code Review; these review-request jobs make up 69\% of the population's Validation asks. The manually coded sample excludes them, because they are labeled by rule, so its \rqValidSampPct\% reflects developer-initiated review asks and accounts for the gap between the two.

Compared with IDE chat, the shift is clear for questions and modest for new work: Tang et al.~\cite{tang2026programming} label 19.2\% of all chat messages as Inquiry, against 4.6\% of our asks, and 15.9\% of session-opening messages as New Implementation, against 18.2\%. Because their shares count every label a message carries while ours count only the primary one, and our codebook is adapted from theirs, these differences are indicative rather than exact.

Because we adapt the codebook to the delegation setting, it does not keep chat's dialogue-management intents as separate labels. Pure conversational moves such as confirmations and continuations have no counterpart in a one-shot task statement. Corrective moves such as reporting that a result missed the intent, or that an earlier fix did not work, are folded into the task label they carry: a correction that redirects code becomes Iterative Modification, and a report that a problem persists becomes Unspecified Failure. The taxonomy therefore records what the developer wants done rather than the conversational act, and a developer's supporting context is folded into the intent it serves. We return to these corrective moves in \rqc, where the follow-up rounds are classified with the same labels.

Asks often combine intents: \rqMultiPct\% carry more than one label. The common combinations attach a change to the reason for it. Iterative Modification pairs with Symptom Description in \rqComboChgSym\% of multi-intent asks, with Toolchain Operation in \rqComboChgTool\%, and with Log Paste in \rqComboChgLog\%; New Implementation pairs most often with Toolchain Operation (\rqComboNewTool\%). Asks coded Others are rare (\rqOthersPct\%) and carry no recoverable request: a reference with no instruction attached---a lone link to a pull request, a bare file path, or a fragment that trails off (``in this branch, we\ldots'')---or an off-topic message such as a bare acknowledgement (``rebased from the develop branch'') or a one-line complaint about the agent.

The asks concentrate on end-to-end code authoring and failure reporting, with new-feature requests a sizable minority and question-oriented intents rare.

\textbf{Population characterization.} The \npopulation labelled asks come from 37{,}793 distinct repositories and 35{,}081 distinct task creators, so no small set of projects or developers dominates. Collapsing the raw event types into four entry points, asks arrive through pull-request comments and reviews (34.5\%), issue assignments (29.6\%), the GitHub web interface (24.5\%), and external tools and IDEs (10.4\%). Entry point relates to intent: issue assignments are mostly Code Authoring (62.5\%) and Failure Reporting (28.1\%), with almost no questions; pull-request-comment asks split between Code Authoring (33.5\%) and Validation (33.0\%), the latter driven by the agent's review-request jobs; the web interface and external tools carry a broader mix that includes the few Inquiry asks (about 10\% each). Most asks reference a repository artifact: \rqArtifactPct\% either enter through an issue or pull request to which they are attached (\rqAnchorPct\%) or name a file, error, code block, or issue number in their text (\rqLexicalPct\% of all asks), leaving under a quarter that specify the task in prose alone. The share is highest for Validation (\rqArtifactVA\%) and Failure Reporting (\rqArtifactFR\%), both usually tied to an existing pull request, and lowest for Inquiry (\rqArtifactIN\%), where questions more often stand on their own. Asks that carry developer-typed text (\rqTypedPct\% of asks; the remainder are the bodies of linked issues and pull requests, which the dataset keeps only in the session logs) have a median length of \rqPromptMedWords words (IQR \rqPromptIQRlo--\rqPromptIQRhi), with Code Authoring asks the longest (median \rqMedWordsCA words) and Delegation the shortest (\rqMedWordsDE). We detect artifact references lexically and structurally rather than by reading each linked issue, so the share is a lower bound on how often developers ground an ask in concrete context.

\textbf{Classifier validation.} We validate the classifier against the \nsample manually coded sessions: it agrees with the human labels at Cohen's $\kappa$ = 0.66 macro-averaged across the fourteen labels by binary presence, above the agreement between human coders under the final codebook (0.62), so the classifier meets our acceptance criterion. Per main category, precision and recall are 0.84 / 0.90 for Code Authoring, 0.80 / 0.79 for Failure Reporting, 0.85 / 0.78 for Delegation, 0.70 / 0.86 for Validation, 0.83 / 0.66 for Inquiry, and 1.00 / 0.33 for Others. The classifier is accurate on the dominant categories. It confuses Code Authoring with Failure Reporting in both directions: the case of an ask that changes code to fix a described fault, and reads some Delegation asks as Code Authoring. It under-detects Others (recall 0.33): where a human coder found no actionable intent, the classifier usually assigned a concrete one. The inspected Others asks were problem statements with repository context but no explicit request: one stated a fact about a release-pipeline configuration file (stage-level checks apply only to named stages), and another was a lone path to a to-do document; each gave the agent context while asking for nothing. Because the sample mixes asks with round prompts and excludes review requests, its distribution does not estimate the distribution of asks. It nonetheless agrees with the population of asks on the dominant categories (Code Authoring \rqCodeAuthPct\% vs.\ 48.4\%; Failure Reporting \rqFailRepPct\% in both) and departs most for Validation (\rqValidPct\% vs.\ \rqValidSampPct\%), where the population includes review requests labeled by rule, and for subcategories whose share differs between asks and rounds (\tab{tab:rq3}), such as New Implementation.

\summarybox{Answer to \rqa{}}{Developers ask the agent for \emph{code authoring} (\rqCodeAuthPct\%) and \emph{failure reporting} (\rqFailRepPct\%), roughly seven in ten asks, while question-oriented intents are rare (Inquiry \rqInquiryPct\%). Developers state the whole task upfront in a single ask.}

\subsection{\rqB}
\label{sec:res-rq2}
\tab{tab:rq2} reports outcomes per ask type. Most delegated tasks are one-shot: fewer than a third of tasks draw any developer round, so the typical task returns a pull request from the opening ask with no further developer session. The types differ here too, as Inquiry reopens most often (\rqPctRoundIN\% of its tasks draw a round) and Validation least (\rqPctRoundVA\%).

The cost of an ask, measured by the output tokens the agent generates, separates the types sharply (Kruskal-Wallis $H$ = \rqTokKW, $p <$  0.001). Code Authoring is the most generative (median \rqOutCA\ output tokens), ahead of Failure Reporting (\rqOutFR) and Inquiry (\rqOutIN), while Validation generates the least (\rqOutVA) because a review request inspects an existing pull request instead of writing one (Cliff's $\delta$ up to 0.68 between authoring and review). Input tokens dwarf output everywhere (median \rqInMedAll\ versus \rqOutAll\ per task), because the agent re-reads repository context each turn and much of it is cached; we therefore measure cost by output tokens and report the per-session billing credits only as a secondary number: because billing is per session, the median task is charged a single premium-request credit regardless of ask type (zero for review requests, which the agent does not re-run), so credits track the number of runs rather than the work produced.

Merge rates differ across types ($\chi^2$ = 3564, df = 5, $p <$ 0.001). Code Authoring merges at \rqMergeCA\%, Delegation at \rqMergeDE\%, and Failure Reporting at \rqMergeFR\%, while Inquiry merges least at \rqMergeIN\%. The overall rate is \rqMergeAll\% over resolved pull requests, so roughly one resolved pull request in four is rejected. This sits well above earlier reports: Abujadallah et al.~\cite{abujadallah2026rejection} found 46\% of agent fixes rejected on AIDev, against about 23\% here, and the gap holds for the authoring types on their own.

Change sizes are skewed and type-dependent. Failure Reporting produces the most surgical diffs (median \rqChangeFR\ lines), Inquiry the largest (\rqChangeIN\ lines), and Code Authoring, Validation, and Delegation fall between (\rqChangeCA, \rqChangeVA, and \rqChangeDE\ lines).

Inquiry is the least reliable ask: it merges least, yields the largest diffs, and still generates substantial output, because a question still comes back as a change.

Validation asks are a separate case. They are mostly review requests, where the agent inspects an existing pull request rather than opening its own, so their low output (\rqOutVA\ tokens) and high merge rate (\rqMergeVA\%) describe the reviewed pull request, not a change the agent authored. We report them in \tab{tab:rq2} but set them aside when comparing authoring outcomes. As a check, we recompute every metric on the manually labeled sample. The merge-rate ordering of the dominant types reproduces the population (Code Authoring 80\% vs.\ \rqMergeCA\%, Failure Reporting 74\% in both, Validation 81\% vs.\ \rqMergeVA\%); the smaller types hold too few sampled tasks to rank. Drawn at the session level and including round prompts, the sample over-weights long, multi-session tasks, so its absolute token and change-size medians exceed the population’s; we therefore base the comparison on the classifier population and report the full cross-check in the replication package.

\input{200_Table/Sec4_RQ2_Outcomes}

\summarybox{Answer to \rqb{}}{Ask types diverge on both cost and outcome. Code Authoring is the most generative (\rqOutCA\ output tokens) and, with Delegation, merges most often (\rqMergeCA\% and \rqMergeDE\%); Validation generates the least (\rqOutVA), as it reviews rather than writes; and Inquiry merges least (\rqMergeIN\%). Overall, 23\% of resolved pull requests are rejected, against 46\% of agent fixes reported on AIDev.}

\subsection{\rqC}
\label{sec:res-rq3}
Of the \npopulation tasks, \rqThreeTasksWith\ (\rqThreePctWith\%) draw at least one round, with a median of \rqThreeMedRounds\ rounds among them. The rounds are where much of the work goes: for tasks that have them, the rounds generate \rqThreeTokShare\% of the task's output tokens (median share per task \rqThreeMedTokShare\%). Total output tokens correlate with the number of rounds (Spearman $\rho$ = \rqThreeRhoTokRounds) and, almost as strongly, with change size ($\rho$ = \rqThreeRhoTokChange); even first-session output tracks change size ($\rho$ = \rqThreeRhoTokFirstChange): a task is expensive both because it was steered repeatedly and because the change it produced was large, with steering the slightly stronger driver. \tab{tab:rq3} shows the distribution of intents over follow-up prompts next to the distribution over asks, and the repeat rate per intent. The rounds do not reproduce the distribution of asks. Iterative Modification climbs from \rqIterModPct\% of asks to \rqThreeIterModRound\% of rounds, while New Implementation collapses from \rqNewImplPct\% to \rqThreeNewImplRound\%: the rounds are where developers steer existing code, not where they request new work. Toolchain Operation also grows (to \rqThreeToolRound\% of rounds) as developers ask the agent to rebase, commit, or re-run, and short comprehension questions appear more often than in asks. Rounds mostly continue the mode of their ask: Code Authoring asks are followed chiefly by more code changes (56.7\%), Validation asks by more review (61.7\%), while Failure Reporting asks split between fixes (41.2\% Code Authoring) and renewed failure reports (30.2\%)---the churn that gives Failure Reporting the highest repeat rate (\rqThreeRepFR\%) in \tab{tab:rq3}, against Validation's lowest (\rqThreeRepVA\%). Overall, \rqThreeRepTotal\% of rounds are followed by another corrective round. 
Yet convergence, not abandonment, is the usual outcome: counting all tasks, including those without a resolved pull request, tasks with at least one round end merged slightly more often than one-shot tasks (\rqThreeMergeRoundTasks\% vs \rqThreeMergeOneShot\%), and only \rqThreeTakeover\% of tasks with rounds end in a human takeover, a figure that edges up with each added round.
The sequences show both arcs. A converging task reads as a chain of narrowing corrections: a developer reports a platform-specific test failure, asks whether a lookup depends on file order, then has the agent make it deterministic, and the pull request merges. A takeover reads as the developer stepping out of the loop: after reporting a failing build and asking for a rebase over two rounds, the developer pushes the fix to the branch directly. The residual friction echoes the dominant rejection reason on AIDev~\cite{abujadallah2026rejection}: developers re-report a wrong or incomplete change rather than accept it, and the task cycles through further corrective rounds.

\input{200_Table/Sec4_RQ3_Rounds}

\summarybox{Answer to \rqc{}}{Rounds generate \rqThreeTokShare\% of a steered task's output tokens, and cost grows with round count ($\rho$ = \rqThreeRhoTokRounds) and change size ($\rho$ = \rqThreeRhoTokChange), the former slightly more. Steering, not new requests, fills rounds (Iterative Modification \rqThreeIterModRound\%, up from \rqIterModPct\% of asks), and although \rqThreeRepTotal\% of rounds draw another corrective round, most tasks converge; only \rqThreeTakeover\% end in manual takeover.}

%% file: 200_Table/Sec4_RQ1_AskTypes.tex
\begin{table*}[t]
\caption{Ask types, coded with an adapted subset of the behavioral intent taxonomy of Tang et al.~\cite{tang2026programming}. 
}
\label{tab:rq1}
\centering
\footnotesize
\setlength{\tabcolsep}{3pt}
\begin{tabularx}{\textwidth}{l>{\raggedright\arraybackslash}Xrrrr}
\toprule
 & & \multicolumn{2}{c}{Sample (manual)} & \multicolumn{2}{c}{Population (classifier)} \\
\cmidrule(lr){3-4} \cmidrule(lr){5-6}
Ask type (primary label) & Definition & \# & \% & \# & \% \\
\midrule
\textbf{1. Code Authoring} & The ask wants code written, changed, or tuned. & 186 & 48.4 & 160,345 & 49.4 \\
\quad 1.1 New Implementation & Add functionality that does not yet exist. & 41 & 10.7 & 59,043 & 18.2 \\
\quad 1.2 Iterative Modification & Change, extend, or constrain existing or in-progress code. & 140 & 36.5 & 99,503 & 30.6 \\
\quad 1.3 Unspecified Authoring & Write or change code when new-vs-change is unclear from context. & 5 & 1.3 & 1,799 & 0.6 \\
\midrule
\textbf{2. Failure Reporting} & The ask reports that something is broken or misbehaving. & 81 & 21.1 & 68,368 & 21.1 \\
\quad 2.1 Log Paste & Hand over raw machine output, e.g., stack traces or build logs. & 41 & 10.7 & 21,371 & 6.6 \\
\quad 2.2 Symptom Description & Explain a malfunction in prose rather than through logs. & 26 & 6.8 & 40,268 & 12.4 \\
\quad 2.3 Unspecified Failure & Report a failure (``fix it'', ``still broken'') with no log or symptom detail. & 14 & 3.6 & 6,729 & 2.1 \\
\midrule
\textbf{3. Inquiry} & The ask seeks information or advice rather than code. & 30 & 7.8 & 14,950 & 4.6 \\
\quad 3.1 Planning \& Consultation & Ask how to proceed or which design option to take. & 16 & 4.2 & 6,967 & 2.1 \\
\quad 3.2 Project Comprehension & Ask how the existing code or project currently works. & 10 & 2.6 & 6,945 & 2.1 \\
\quad 3.3 General Knowledge Query & Ask a technical question independent of this project. & 4 & 1.0 & 1,038 & 0.3 \\
\midrule
\textbf{4. Validation} & The ask wants the agent to check code or its execution. & 22 & 5.7 & 43,337 & 13.3 \\
\quad 4.1 Code Review & Examine code for correctness or quality without running it. & 20 & 5.2 & 42,786 & 13.2 \\
\quad 4.2 Runtime Inspection & Check a run, test output, or terminal. & 2 & 0.5 & 551 & 0.2 \\
\midrule
\textbf{5. Delegation} & The ask hands off a written deliverable or an action in the environment. & 51 & 13.3 & 34,008 & 10.5 \\
\quad 5.1 Documentation & Write artifacts such as docs, comments, or progress logs. & 17 & 4.4 & 16,436 & 5.1 \\
\quad 5.2 Toolchain Operation & Run, build, commit, deploy, or operate the toolchain. & 34 & 8.9 & 17,572 & 5.4 \\
\midrule
\textbf{6. Others} & Empty, off-topic, or a bare acknowledgement with no recoverable intent. & 14 & 3.6 & 3,687 & 1.1 \\
\midrule
Total & & \nsample & 100.0 & 324,695 & 100.0 \\
\bottomrule
\end{tabularx}
\end{table*}

%% file: 200_Table/Sec4_RQ2_Outcomes.tex
\begin{table}[t]
\caption{Per-ask-type outcomes.
}
\label{tab:rq2}
\centering
\setlength{\tabcolsep}{4pt}
\begin{tabular}{lrrrrr}
\toprule
Ask type & \makecell[r]{Input\\tokens} & \makecell[r]{Output\\tokens} & \makecell[r]{Change\\size} & \makecell[r]{Merge\\rate} & \makecell[r]{\% w/\\round} \\
\midrule
Code Authoring    & 2.8M & 17.4k & 137 & 78\% & 33\% \\
Failure Reporting & 2.7M & 15.9k & 46  & 74\% & 28\% \\
Inquiry           & 1.6M & 14.0k & 162 & 57\% & 41\% \\
Validation        & 0.4M & 3.5k  & 139 & 83\% & 17\% \\
Delegation        & 1.2M & 9.2k  & 115 & 79\% & 25\% \\
Others            & 0.4M & 3.6k  & 126 & 63\% & 17\% \\
\midrule
All               & 1.9M & 12.7k & 105 & 77\% & 29\% \\
\bottomrule
\end{tabular}
\end{table}

%% file: 200_Table/Sec4_RQ3_Rounds.tex
\begin{table}[t]
\caption{Intents of follow-up prompts (rounds), classified with the taxonomy of \tab{tab:rq1}. 
}
\label{tab:rq3}
\centering
\scriptsize
\setlength{\tabcolsep}{4pt}
\begin{tabular}{lrrrr}
\toprule
 & \multicolumn{2}{c}{Rounds} & Asks & Repeated \\
 & \multicolumn{2}{c}{$n$ = 247{,}838} & \% & \% \\
\cmidrule(lr){2-3}
Intent (primary label) & \# & \% & & \\
\midrule
\textbf{1. Code Authoring} & 121{,}276 & 48.9 & 49.4 & 53 \\
\quad 1.1 New Implementation & 17{,}802 & 7.2 & 18.2 & 52 \\
\quad 1.2 Iterative Modification & 102{,}500 & 41.4 & 30.6 & 53 \\
\quad 1.3 Unspecified Authoring & 974 & 0.4 & 0.6 & 51 \\
\midrule
\textbf{2. Failure Reporting} & 49{,}835 & 20.1 & 21.1 & 60 \\
\quad 2.1 Log Paste & 13{,}872 & 5.6 & 6.6 & 63 \\
\quad 2.2 Symptom Description & 27{,}170 & 11.0 & 12.4 & 61 \\
\quad 2.3 Unspecified Failure & 8{,}793 & 3.5 & 2.1 & 53 \\
\midrule
\textbf{3. Inquiry} & 21{,}632 & 8.7 & 4.6 & 44 \\
\quad 3.1 Planning \& Consultation & 8{,}534 & 3.4 & 2.1 & 48 \\
\quad 3.2 Project Comprehension & 11{,}674 & 4.7 & 2.1 & 42 \\
\quad 3.3 General Knowledge Query & 1{,}424 & 0.6 & 0.3 & 37 \\
\midrule
\textbf{4. Validation} & 17{,}000 & 6.9 & 13.3 & 22 \\
\quad 4.1 Code Review & 15{,}420 & 6.2 & 13.2 & 20 \\
\quad 4.2 Runtime Inspection & 1{,}580 & 0.6 & 0.2 & 49 \\
\midrule
\textbf{5. Delegation} & 34{,}384 & 13.9 & 10.5 & 33 \\
\quad 5.1 Documentation & 10{,}489 & 4.2 & 5.1 & 37 \\
\quad 5.2 Toolchain Operation & 23{,}895 & 9.6 & 5.4 & 31 \\
\midrule
\textbf{6. Others} & 3{,}711 & 1.5 & 1.1 & 40 \\
Total & 247{,}838 & 100.0 & 100.0 & 48 \\
\bottomrule
\end{tabular}
\end{table}

%% file: 6_Implication.tex
\section{Implications}
\label{sec:implications}

\textbf{Researchers should evaluate the round, not only the ask.} Benchmarks such as SWE-bench score the first session: an issue goes in and a patch comes out. In the field that session is the fixed part of the price: it is billed as a single premium request whatever is asked, and for seven in ten tasks it is the whole task. Where delegation gets expensive is in the rounds. They generate \rqThreeTokShare\% of a steered task's output tokens, \rqThreeRepTotal\% of them are followed by another corrective round, and a failure report in a round is the one most often followed by yet another correction (\rqThreeRepFR\%; pasting the log does not lower it, 63\%). The capability that the expensive tasks pay for is taking a reviewer's comment on an existing pull request and landing the fix, and benchmarks rarely score it. \dataset supplies the material: the pull request, the comment, the session it started, and whether a further correction followed, which our round labels turn into a scored task.

\textbf{Researchers should study the rounds as requirements elicitation.} Delegation does not remove specification work; it moves it after the artifact exists. New Implementation falls from \rqNewImplPct\% of asks to \rqThreeNewImplRound\% of rounds, while Iterative Modification rises from \rqIterModPct\% to \rqThreeIterModRound\%: developers state what they want, and refine it against a concrete pull request. Requirements engineering for AI agents has so far focused on what goes into the prompt before the agent runs. Our data suggest that much of the elicitation happens in review, where each comment refines the requirement against the agent's attempt, and that this is where tool support and research attention are missing.

\textbf{Agent builders should let the agent answer questions instead of opening pull requests for them.} Inquiry asks merge least (\rqMergeIN\%) and often return a change nobody asked for, and Project Comprehension doubles its share from asks to rounds. A developer who asks how something works receives a code change, because the pull request is the agent's only medium of response. Detecting question intents at the entry point and answering them in place, as a comment on the issue or pull request, would spare both the session and the review of a change nobody asked for.

\textbf{Agent builders should stop charging a full session for a round that asks for no code change.} A session's cost is reading, not writing: the median task consumes 1.9M input tokens for 12.7k output tokens, and every session starts in a fresh clone of the repository (Section~\ref{sec:background}), so a round pays for that read whatever it asks for. About one round in seven asks for nothing that needs it. Toolchain Operation rounds (9.6\%) ask for a rebase, a commit, or a re-run, and Project Comprehension rounds (4.7\%, more than double their share among asks) ask how the code or the change now works. A rebase or re-run that raises no conflict can be handled by a bot, and an explanation can be answered from the log of the session that made the change, which records every file it read and every edit it made; neither needs a new session or a fresh exploration of the codebase.

\textbf{Developers should say what to change rather than that it is still broken.} In the rounds, a comment that redirects the change settles the matter more often than one that re-reports the failure: Iterative Modification rounds draw a further correction 53\% of the time, Failure Reporting rounds 60\%, and pasting the log does not help (Log Paste 63\%). The comparison is not causal. A failure that must be re-reported is also a harder one, and a developer who knows what to change can say so while one who only sees the failure cannot. Still, the rounds that converge are the ones that tell the agent where to go, and when the developer does know, saying it is the shorter path.

%% file: 7_Threats.tex
\section{Threats to Validity}
\label{sec:threats}

\textbf{Construct validity.} Rounds are observed as follow-up sessions, so steering that happens out of band, for example in team chat, is invisible to us, and a takeover is visible only when a developer pushes to the agent's branch; both are lower bounds. Output tokens, our cost metric, are recorded for \rqTokCoverage\% of tasks; the rest, whose session logs we lack, are treated as missing, and because coverage is slightly higher for multi-round tasks the token medians may modestly overstate the typical task. Merge status is observed at a single point in time, so we compute the merge rate over resolved pull requests only. Ask types are assigned from the initiating prompt, which may understate or overstate the work the developer expected.

\textbf{Internal validity.} Classification is subjective, and most of our estimates rest on the classifier. Human coders reached moderate agreement (per-label $\kappa = 0.62$ under the final codebook), and 354 of the final labels come from a single coder; we mitigated this with two calibration rounds. The classifier agrees with the final labels at $\kappa = 0.66$, with the lowest recall for Inquiry and Others, the least reliable categories. Our validation also covers which labels the classifier assigns, not which one it ranks first as primary; however, the ordering follows Tang et al.~\cite{tang2026programming}, and only \rqMultiPct\% of asks carry more than one label. Finally, ask type is not randomly assigned, so we avoid causal language in \rqb.

\textbf{External validity.} \dataset covers public repositories with more than 10 stars, a single platform (the \agent), and a single snapshot through August 2026. Our findings may not transfer to private or enterprise repositories or to other agent products, and agent capabilities evolve quickly; our replication package supports re-running the study on dataset updates.

%% file: 8_Conclusion.tex
\section{Conclusion}
\label{sec:conclusion}

In this paper, we studied what developers delegate to the \agent, what each type of ask costs, and whether the rounds that follow bring the task to a merge. Developers delegate code work rather than conversation: code authoring (\rqCodeAuthPct\%) and failure reporting (\rqFailRepPct\%) dominate, and questions are rare. Most tasks are one-shot and cheap, but outcomes diverge by ask type: Delegation and Code Authoring merge most often (\rqMergeDE\% and \rqMergeCA\%), Inquiry least (\rqMergeIN\%), and the overall 77\% merge rate means a 23\% rejection rate, against 46\% reported on AIDev. Follow-up rounds generate \rqThreeTokShare\% of a steered task's output tokens and consist mainly of iterative modification; about half (\rqThreeRepTotal\%) draw another corrective round, yet most tasks converge and only \rqThreeTakeover\% end in a manual takeover. Scoped, artifact-grounded asks are a good deal; open-ended asks and repeated re-steering are where delegation turns expensive.

%% file: 0_main_MSR.bbl
\begin{thebibliography}{10}
\providecommand{\url}[1]{#1}
\csname url@samestyle\endcsname
\providecommand{\newblock}{\relax}
\providecommand{\bibinfo}[2]{#2}
\providecommand{\BIBentrySTDinterwordspacing}{\spaceskip=0pt\relax}
\providecommand{\BIBentryALTinterwordstretchfactor}{4}
\providecommand{\BIBentryALTinterwordspacing}{\spaceskip=\fontdimen2\font plus
\BIBentryALTinterwordstretchfactor\fontdimen3\font minus
  \fontdimen4\font\relax}
\providecommand{\BIBforeignlanguage}[2]{{%
\expandafter\ifx\csname l@#1\endcsname\relax
\typeout{** WARNING: IEEEtran.bst: No hyphenation pattern has been}%
\typeout{** loaded for the language `#1'. Using the pattern for}%
\typeout{** the default language instead.}%
\else
\language=\csname l@#1\endcsname
\fi
#2}}
\providecommand{\BIBdecl}{\relax}
\BIBdecl

\bibitem{agentlogs}
J.~Richards, K.~Horikawa, Y.~Fan, Y.~Kashiwa, and M.~Wessel, ``Agentlogs: A
  dataset for opening the black box of github's cloud agent,'' \emph{arXiv
  preprint arXiv:2608.29204}, 2026.

\bibitem{github-copilot-agents}
{GitHub}, ``{GitHub Copilot}: Agents on {GitHub},''
  \url{https://github.com/features/copilot/agents}, accessed: 2026-08-26.

\bibitem{github-cloud-agent}
{GitHub Docs}, ``About {GitHub Copilot} cloud agent,''
  \url{https://docs.github.com/en/copilot/concepts/agents/cloud-agent/about-cloud-agent},
  accessed: 2026-08-26.

\bibitem{tang2026programming}
N.~Tang, C.~Chen, Z.~Fang, G.~Xu, M.~Dhakal, Y.~Shi, C.~McMillan, Y.~Huang, and
  T.~J.-J. Li, ``Programming by chat: A large-scale behavioral analysis of
  11,579 real-world {AI}-assisted {IDE} sessions,'' \emph{arXiv preprint
  arXiv:2604.00436}, 2026.

\bibitem{abujadallah2026rejection}
M.~Abujadallah, A.~Arabat, and M.~Sayagh, ``Understanding the rejection of
  fixes generated by agentic pull requests: Insights from the {AIDev}
  dataset,'' \emph{arXiv preprint arXiv:2606.13468}, 2026.

\bibitem{hao2024shared}
H.~Hao, K.~A. Hasan, H.~Qin, M.~Macedo, Y.~Tian, S.~H.~H. Ding, and A.~E.
  Hassan, ``An empirical study on developers' shared conversations with
  {ChatGPT} in {GitHub} pull requests and issues,'' \emph{Empirical Software
  Engineering}, vol.~29, 2024.

\bibitem{xiao2024devgpt}
T.~Xiao, C.~Treude, H.~Hata, and K.~Matsumoto, ``{DevGPT}: Studying
  developer-{ChatGPT} conversations,'' in \emph{Proceedings of the 21st
  International Conference on Mining Software Repositories (MSR)}, 2024, pp.
  227--230.

\bibitem{li2026aidev}
H.~Li, H.~Zhang, and A.~E. Hassan, ``{AIDev}: Studying {AI} coding agents on
  {GitHub},'' in \emph{Proceedings of the 23rd International Conference on
  Mining Software Repositories (MSR)}, 2026.

\bibitem{replication}
{Anonymous Author(s)}, ``Replication package for ``fix this, please'': An
  empirical study of what developers ask github's coding agent to do,''
  \url{https://anonymous.4open.science/r/fix-this-please-complete-C6E0/}, 2026,
  anonymized for double-blind review.

\bibitem{github-integrations}
{GitHub Docs}, ``About {Copilot} integrations,''
  \url{https://docs.github.com/en/copilot/concepts/tools/about-copilot-integrations},
  accessed: 2026-08-26.

\bibitem{richards2026notwo}
J.~Richards, B.~Alves~de Oliveira, I.~Oliveira, I.~Wiese, and M.~Wessel, ``No
  two developers think alike: How problem-solving styles and experience shape
  needs in conversational interaction with {Copilot},'' \emph{arXiv preprint
  arXiv:2606.19216}, 2026.

\bibitem{jimenez2024swebench}
C.~E. Jimenez, J.~Yang, A.~Wettig, S.~Yao, K.~Pei, O.~Press, and K.~Narasimhan,
  ``{SWE-bench}: Can language models resolve real-world {GitHub} issues?'' in
  \emph{Proceedings of the International Conference on Learning Representations
  (ICLR)}, 2024.

\bibitem{siddiq2024quality}
M.~L. Siddiq, L.~Roney, J.~Zhang, and J.~C.~S. Santos, ``Quality assessment of
  {ChatGPT} generated code and their use by developers,'' in \emph{Proceedings
  of the 21st International Conference on Mining Software Repositories (MSR),
  Mining Challenge}, 2024.

\bibitem{msr2024refactoring}
E.~A. AlOmar, A.~Venkatakrishnan, M.~W. Mkaouer, C.~D. Newman, and A.~Ouni,
  ``How to refactor this code? an exploratory study on developer-{ChatGPT}
  refactoring conversations,'' in \emph{Proceedings of the 21st International
  Conference on Mining Software Repositories (MSR), Mining Challenge}, 2024.

\bibitem{ehsani2026fail}
R.~Ehsani, S.~Pathak, S.~Rawal, A.~Al~Mujahid, M.~M. Imran, and P.~Chatterjee,
  ``Where do {AI} coding agents fail? an empirical study of failed agentic pull
  requests in {GitHub},'' in \emph{Proceedings of the 23rd International
  Conference on Mining Software Repositories (MSR)}, 2026, pp. 807--811.

\bibitem{security-agentic-prs}
M.~L. Siddiq, X.~Zhao, V.~C. Lopes, B.~Casey, and J.~C. Santos, ``Security in
  the age of ai teammates: An empirical study of agentic pull requests on
  github,'' \emph{Information and Software Technology}, p. 108333, 2026.

\bibitem{security-insights-prs}
M.~F. Rabbi, A.~K. Turzo, A.~I. Champa, and M.~F. Zibran, ``Insights into
  security-related ai-generated pull requests,'' \emph{arXiv preprint
  arXiv:2604.19965}, 2026.

\bibitem{mobile-adoption}
M.~A. Khan, H.~Ali, M.~Rana, M.~S. Ilyas, and A.~A. Bangash, ``On the adoption
  of ai coding agents in open-source android and ios development,'' in
  \emph{Proceedings of the 23rd International Conference on Mining Software
  Repositories}, 2026, pp. 893--897.

\bibitem{watanabe2026communicate}
K.~Watanabe, R.~Tsuchida, T.~Monno, B.~Huang, K.~Yamasaki, Y.~Fan, K.~Shimari,
  and K.~Matsumoto, ``How {AI} coding agents communicate: A study of pull
  request description characteristics and human review responses,'' \emph{arXiv
  preprint arXiv:2602.17084}, 2026.

\bibitem{rooijendijk2026cve}
P.~Rooijendijk, C.~Treude, and M.~Wessel, ``Who said {CVE}? how vulnerability
  identifiers are mentioned by humans, bots, and agents in pull requests,'' in
  \emph{Proceedings of the 23rd International Conference on Mining Software
  Repositories (MSR)}, 2026, pp. 994--998.

\bibitem{takerngsaksiri2026finishes}
W.~Takerngsaksiri, N.~Duong, and S.~Barnett, ``Who finishes the job? a study of
  follow-up fixes and commit authorship on {AI} coding agent pull requests,''
  \emph{arXiv preprint arXiv:2609.26847}, 2026.

\bibitem{DBLP:conf/icse/GousiosPD14}
\BIBentryALTinterwordspacing
G.~Gousios, M.~Pinzger, and A.~van Deursen, ``An exploratory study of the
  pull-based software development model,'' in \emph{36th International
  Conference on Software Engineering, {ICSE} '14, Hyderabad, India - May 31 -
  June 07, 2014}.\hskip 1em plus 0.5em minus 0.4em\relax {ACM}, 2014, pp.
  345--355. [Online]. Available: \url{https://doi.org/10.1145/2568225.2568260}
\BIBentrySTDinterwordspacing

\bibitem{DBLP:conf/icse/TsayDH14}
\BIBentryALTinterwordspacing
J.~Tsay, L.~Dabbish, and J.~D. Herbsleb, ``Influence of social and technical
  factors for evaluating contribution in github,'' in \emph{36th International
  Conference on Software Engineering, {ICSE} '14, Hyderabad, India - May 31 -
  June 07, 2014}.\hskip 1em plus 0.5em minus 0.4em\relax {ACM}, 2014, pp.
  356--366. [Online]. Available: \url{https://doi.org/10.1145/2568225.2568315}
\BIBentrySTDinterwordspacing

\bibitem{DBLP:journals/pacmhci/WesselSSWPCG18}
\BIBentryALTinterwordspacing
M.~S. Wessel, B.~M. de~Souza, I.~Steinmacher, I.~S. Wiese, I.~Polato, A.~P.
  Chaves, and M.~A. Gerosa, ``The power of bots: Characterizing and
  understanding bots in {OSS} projects,'' \emph{Proc. {ACM} Hum. Comput.
  Interact.}, vol.~2, no. {CSCW}, pp. 182:1--182:19, 2018. [Online]. Available:
  \url{https://doi.org/10.1145/3274451}
\BIBentrySTDinterwordspacing

\bibitem{DBLP:journals/jss/GolzadehDLM21}
\BIBentryALTinterwordspacing
M.~Golzadeh, A.~Decan, D.~Legay, and T.~Mens, ``A ground-truth dataset and
  classification model for detecting bots in github issue and {PR} comments,''
  \emph{J. Syst. Softw.}, vol. 175, p. 110911, 2021. [Online]. Available:
  \url{https://doi.org/10.1016/j.jss.2021.110911}
\BIBentrySTDinterwordspacing

\bibitem{github-custom-agents}
{GitHub Docs}, ``About custom agents,''
  \url{https://docs.github.com/en/copilot/concepts/agents/cloud-agent/about-custom-agents},
  accessed: 2026-08-26.

\bibitem{cochran1977sampling}
W.~G. Cochran, \emph{Sampling Techniques}, 3rd~ed.\hskip 1em plus 0.5em minus
  0.4em\relax New York: John Wiley \& Sons, 1977.

\bibitem{cohen1960kappa}
J.~Cohen, ``A coefficient of agreement for nominal scales,'' \emph{Educational
  and Psychological Measurement}, vol.~20, no.~1, pp. 37--46, 1960.

\bibitem{landis1977measurement}
J.~R. Landis and G.~G. Koch, ``The measurement of observer agreement for
  categorical data,'' \emph{Biometrics}, vol.~33, no.~1, pp. 159--174, 1977.

\bibitem{kruskal1952ranks}
W.~H. Kruskal and W.~A. Wallis, ``Use of ranks in one-criterion variance
  analysis,'' \emph{Journal of the American Statistical Association}, vol.~47,
  no. 260, pp. 583--621, 1952.

\bibitem{mann1947test}
H.~B. Mann and D.~R. Whitney, ``On a test of whether one of two random
  variables is stochastically larger than the other,'' \emph{The Annals of
  Mathematical Statistics}, vol.~18, no.~1, pp. 50--60, 1947.

\bibitem{holm1979simple}
S.~Holm, ``A simple sequentially rejective multiple test procedure,''
  \emph{Scandinavian Journal of Statistics}, vol.~6, no.~2, pp. 65--70, 1979.

\bibitem{cliff1993dominance}
N.~Cliff, ``Dominance statistics: Ordinal analyses to answer ordinal
  questions,'' \emph{Psychological Bulletin}, vol. 114, no.~3, pp. 494--509,
  1993.

\end{thebibliography}
